\documentclass{nature}
\usepackage[T1]{fontenc}
\usepackage[utf8]{inputenc}
\usepackage[british]{babel}
\usepackage{graphicx}
\usepackage{amsmath,amssymb}
\usepackage[font={small,sf,stretch=1},labelfont=bf,labelsep=space]{caption}
\DeclareCaptionType{extendeddatafigure}[Extended Data Fig.][List of Extended Data Figures]
\DeclareCaptionType{extendeddatatable}[Extended Data Table][List of Extended Data Tables]
\usepackage[hidelinks]{hyperref}
\usepackage{placeins}
\usepackage{microtype}
\usepackage[a4paper,margin=20mm,footskip=10mm]{geometry}

\usepackage{multirow}

\spacing{1}
\hypersetup{
  pdftitle={Subdaily geopotential sensing with paired optical lattice clocks},
  pdfauthor={Ichiro Ushijima, Masao Takamoto, Tomoya Akatsuka, Hiromitsu Imai, Toshikazu Hashimoto, Katsuya Oguri, Tetsuomi Sogawa, Yoshiyuki Tanaka, Yosuke Aoki, Takaaki Jike, Yoshiaki Tamura, Hidetoshi Katori}
}
\let\NatureInlineIncludeGraphics\includegraphics
\makeatletter
\renewenvironment{figure}{\@float{figure}}{\end@float}

\AtBeginDocument{\let\includegraphics\NatureInlineIncludeGraphics}
\makeatother

\title{Subdaily geopotential sensing with paired optical lattice clocks}
\author{Ichiro Ushijima$^{1,2}$, Masao Takamoto$^{2}$, Tomoya Akatsuka$^{3}$, Hiromitsu Imai$^{3}$,\\
Toshikazu Hashimoto$^{4}$, Katsuya Oguri$^{3}$, Tetsuomi Sogawa$^{5,\dagger}$, Yoshiyuki Tanaka$^{6}$, Yosuke Aoki$^{7}$,\\
Takaaki Jike$^{8}$, Yoshiaki Tamura$^{9,\ddagger}$ and Hidetoshi Katori$^{1,2,*}$}

\begin{document}
\maketitle

\begin{affiliations}
\item Department of Applied Physics, Graduate School of Engineering, The University of Tokyo, Bunkyo-ku, Tokyo 113-8656, Japan
\item Spacetime Engineering Research Team, RIKEN Center for Advanced Photonics, Wako, Saitama 351-0198, Japan
\item Basic Research Laboratories, NTT, Inc., Atsugi, Kanagawa 243-0198, Japan
\item Device Technology Laboratories, NTT, Inc., Atsugi, Kanagawa 243-0198, Japan
\item Science and Core Technology Laboratory Group, NTT, Inc., Atsugi, Kanagawa 243-0198, Japan
\item Department of Earth and Planetary Science, Graduate School of Science, The University of Tokyo, Bunkyo-ku, Tokyo 113-0033, Japan
\item Earthquake Research Institute, The University of Tokyo, Bunkyo-ku, Tokyo 113-0032, Japan
\item Mizusawa VLBI Observatory, National Astronomical Observatory of Japan, Oshu, Iwate 023-0861, Japan
\item Public Relations Center, National Astronomical Observatory of Japan, Oshu, Iwate 023-0861, Japan
\end{affiliations}
\begingroup
\renewcommand{\thefootnote}{\fnsymbol{footnote}}

\footnotetext[1]{Corresponding author:
\text{katori@amo.t.u-tokyo.ac.jp}}

\footnotetext[2]{Present address: Physics and Informatics Laboratories,
NTT Research, Inc., Sunnyvale, CA 94085, USA.}

\footnotetext[3]{Present address: Iwate Industrial Technology Junior College,
 Oshu, Iwate 023-0003, Japan.}
\endgroup
\begin{abstract}
Transient deformation and mass redistribution of the Earth alter
the gravitational potential, providing an observable distinct from
surface displacement\cite{Tanaka2021,Voigt2016}.
Optical clocks measure potential differences through gravitational
redshift\cite{Takano2016,McGrew2018,Takamoto2020,Bothwell2022,Zheng2023,Grotti2024},
and coherent optical frequency transfer enables remote clock
comparisons\cite{Predehl2012,Lisdat2016,Akatsuka2020}.
However, dead time between atomic interrogations aliases clock-laser frequency noise into the measurement, making it difficult to resolve small geopotential variations as they evolve over a few hours.
Here we demonstrate sub-centimetre geopotential sensing using two pairs of strontium optical lattice clocks approximately 400 km apart, connected by a 574-km phase-stabilized fibre link.
Interleaving the interrogation of the two clocks in each pair achieves zero dead time and suppresses this noise\cite{Schioppo2017,Liu2025}, 
yielding a remote comparison instability of approximately $5 \times 10^{-19}$ at 10,000 s. 
With this sensitivity, we track predominantly semidiurnal tidal variations over three days, with a peak fractional frequency shift of approximately $2 \times 10^{-18}$.
Subtracting a prediction informed by solid Earth and ocean tide models\cite{Tamura1987,Matsumoto2001,Agnew2012} and local gravity measurements, without adjusting its amplitude or timing to the clock data, yields a root-mean-square residual equivalent to 8.4 mm in geopotential height for 10,000-s averages.
Differences among tidal predictions reach several millimetres to about a centimetre, highlighting the importance of geophysical modelling at this sensitivity.
These results establish a basis for combining clocks, geometric positioning and gravimetry to constrain models of crustal and mantle dynamics.
\end{abstract}

\vspace{10pt}

\section{Introduction}

Understanding how faults slip and volcanic systems evolve requires observations that resolve deformation and mass redistribution on the timescales over which these processes develop\cite{Gvirtzman2026,Acocella2024}. 
Slow slip, for example, can precede large earthquakes\cite{Obara2016,Kato2012}, but its propagation and transition to rapid rupture remain difficult to track. 
Global Navigation Satellite Systems (GNSSs) measure changes in surface position and constrain the geometry and physical causes of deformation. 
Vertical displacement provides additional constraints on fault slip\cite{Suwa2006}, yet resolving centimetre-scale changes over a few hours remains challenging for GNSS because of satellite geometry and atmospheric propagation effects\cite{Tanaka2021}.
Measurements of gravity and gravitational potential would provide additional constraints on deformation and mass redistribution
of the same evolving Earth, helping to connect surface deformation with subsurface mass redistribution, including magma movement.

Optical clocks provide access to gravitational potential through gravitational redshift: differences in clock rates measure differences in gravitational potential\cite{Takano2016,Tanaka2021}. 
The measured potential responds to both vertical motion of the clock sites and changes in the surrounding gravity field\cite{Voigt2016}, linking clock comparisons directly to geophysical processes. 
Optical lattice clocks have reached fractional uncertainties and instabilities at or below $10^{-18}$ (Ref. \cite{Bloom2014,McGrew2018,Bothwell2022}), corresponding to sub-centimetre changes in equivalent geopotential height. 
For time-dependent geodesy, the challenge is to attain this sensitivity before the signal appreciably evolves. 
In conventional clocks, atomic preparation and detection interrupt interrogation of the clock laser, allowing laser-frequency noise to be aliased into the atomic reference. 
Interleaving two atomic ensembles reduces this dead-time contribution\cite{Schioppo2017,Liu2025}, shortening the averaging time needed to resolve a given potential change. 
Coherent optical frequency transfer between distant sites\cite{Predehl2012,Lisdat2016} then makes this sensitivity available to regional geophysical observations.

Tides provide a natural test of this capability. Lunisolar
forcing, deformation of the solid Earth and ocean tides produce potential
variations that can be modelled on subdaily timescales\cite{Voigt2016}.
In closely related preprints, optical clock comparisons have
resolved tidal potential variations over a continental-scale
baseline within a day\cite{Stahl2026}, and separated the principal
lunar (M$_2$, period 12.42 h) and solar (S$_2$, period 12.00 h)
semidiurnal tidal constituents in a campaign spanning 353
days\cite{Hou2026}.
Here we track a regional differential tidal signal with a peak
fractional frequency shift of approximately $2 \times 10^{-18}$,
resolving its evolution within individual tidal cycles. 
The same tidal forcing produces displacement,
acceleration and potential responses that can be examined with GNSS,
gravimeters and clocks, respectively, providing a basis for assessing
how potential measurements could contribute to observations of less
predictable deformation.

We compare two pairs of strontium optical lattice clocks at the
Wako campus of RIKEN and the Mizusawa VLBI Observatory of the National
Astronomical Observatory of Japan (NAOJ). The two sites are approximately
400 km apart and connected by a 574-km phase-stabilized fibre link.
Interleaved interrogation at each site yields a remote comparison instability
of approximately $5 \times 10^{-19}$ at 10,000 s, enabling the regional
differential signal to be followed across successive tidal cycles. We compare
the record with a prediction informed by local gravity observations and with
different ocean-tide models, whose differences reach several millimetres to
about a centimetre in equivalent geopotential height. We also test the effect
of model timing and consider how clocks could complement GNSS and gravimetry
in studies of transient deformation and longer-term crustal evolution.

\section{Results and discussion}

\subsection{Linking paired clocks for remote geopotential sensing}
\begin{figure}[!htbp]
\centering
\includegraphics[width=\textwidth,height=0.62\textheight,keepaspectratio]{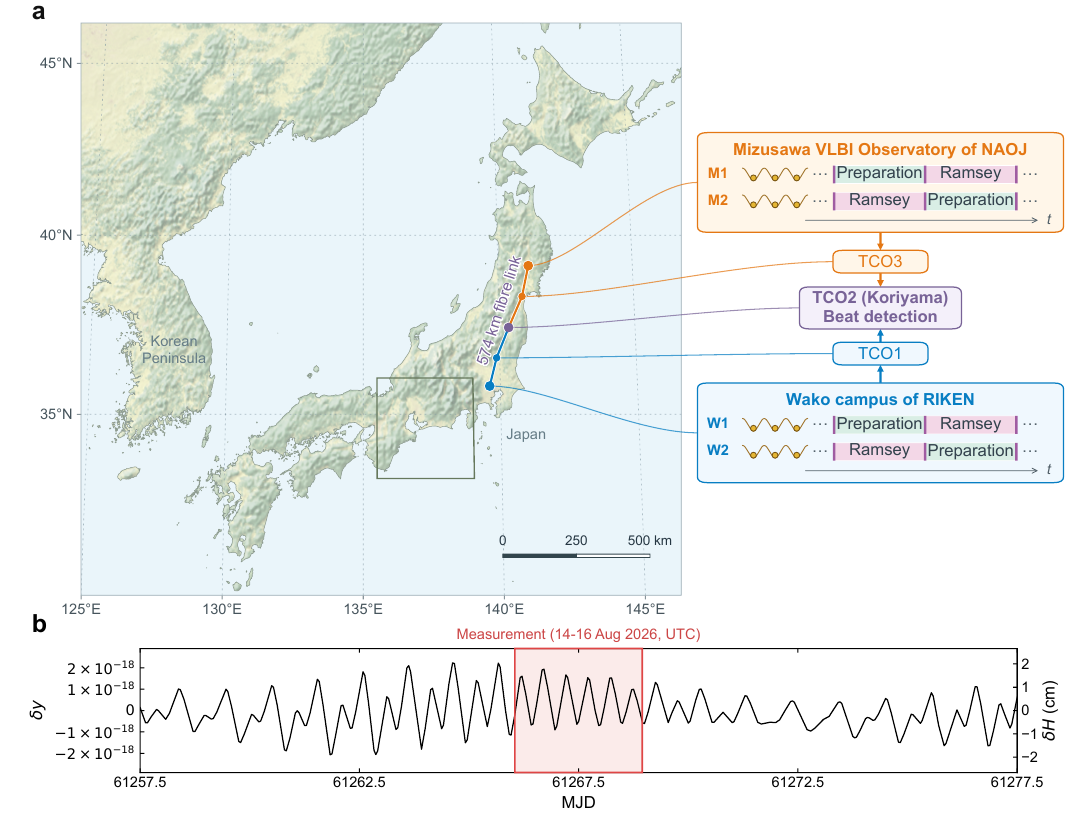}
\caption{\textbf{Optical clock comparison over a long-distance fibre link.} 
\textbf{a}, 
Two clocks at Wako (W1 and W2) and two at Mizusawa (M1 and M2) operate in interleaved Ramsey cycles. At each site, the two clocks interrogate a shared local clock laser.
Within each pair, the aligned purple bars mark simultaneous $\pi/2$ pulses that end one ensemble’s Ramsey interrogation and start the other’s.
A 574-km phase-stabilized fibre link connects the sites through three telecommunication offices: TCO1, TCO2 (Koriyama) and TCO3. 
The remote beat is detected at TCO2.
The solid box marks the map extents of Extended Data Fig.~\ref{fig:ed5}.
\textbf{b,}
The black curve shows the variation \(\delta y\) in the fractional frequency difference between the two clock sites (Mizusawa minus Wako) over 20 days (MJD 61257.5--61277.5; left axis), as predicted by solid Earth and ocean tide models\cite{Tamura1987,Matsumoto2001}. The right axis gives the corresponding change in equivalent geopotential height \(\delta H\) in centimetres.
The semidiurnal oscillations show approximately 15-day amplitude modulation.
The shaded red box marks the measurements on 14--16 August 2026. Time is expressed as modified Julian date (MJD) on the UTC time scale.}
\label{fig:1}
\end{figure}

To resolve a tidal frequency shift, the ticking rates of distant clocks must be compared on the timescale over which the tide evolves. For a tidal signal of order $10^{-18}$ that varies over a few hours, the comparison must reach a fractional frequency instability better than $10^{-18}$ within that interval. This requires a stable optical frequency reference at each site and a link that carries the clock signals to a common comparison point without introducing frequency fluctuations large enough to mask the tidal signal.
Clocks W1 and W2 operated at Wako, and M1 and M2 at Mizusawa, approximately 400 km away in a straight line (Fig.~\ref{fig:1}a). 
This four-clock deployment extends our transportable-clock
platform, previously validated in field operation\cite{Takamoto2020,Ohmae2021}, to
paired, interleaved operation at both sites.
At each site, two atomic ensembles shared a clock laser with an instability of $(1\text{--}2) \times 10^{-16}$ at 1 s. 
Their Ramsey interrogation cycles were interleaved so that one ensemble interrogated the clock laser while the other was prepared and detected. 
The accumulated frequency corrections from their independent atomic servos were fed forward in turn to the output of the 1397-nm clock laser.
The clock signals were transferred by fibre to a telecommunication office (TCO) in Koriyama, designated TCO2, where their beat frequency was measured.

We express the fractional frequency difference between the remote clocks as
\begin{equation}
y(t) = \frac{\nu _{\mathrm{M}}(t) - \nu _{\mathrm{W}}(t)}{\nu _0} \simeq  \frac{\Delta U(t)}{c^{2}}.\label{eq:remote_frequency}
\end{equation}
Here, $\nu_{\mathrm M}(t)$ and $\nu_{\mathrm W}(t)$ are the clock frequencies at Mizusawa and Wako, respectively, and $\nu_0\approx429$~THz is the reference frequency of the $^{87}$Sr clock transition. The speed of light is $c$, and $\Delta U = U_{\mathrm M} - U_{\mathrm W}$ is the effective potential difference, with upward displacement increasing $U$. $\delta y$ denotes the temporal variation in $y$ and corresponds to a change $\delta H \simeq (c^2/g)\delta y$ in equivalent geopotential height, where $g\approx 9.80\,\mathrm{m\,s^{-2}}$ is the mean local gravity at the two sites. Thus, $\delta y = 10^{-18}$ corresponds to $\delta H \simeq 9$ mm. This equivalent height change reflects both vertical motion of the clock sites and changes in the gravity field. When vertical motion dominates, as in models of some earthquakes and volcanic events, $\delta H$ approximates the change in the geometric height difference between the sites\cite{Tanaka2021}.

\FloatBarrier
\subsection{Stability on the timescale of a tide}
Tidal forcing deforms the solid Earth and changes the potential at the clock sites through the direct attraction of the Moon and Sun, the induced response of the Earth and vertical motion of the clock sites. 
Ocean tides contribute through the redistribution of seawater and the Earth’s response to ocean loading\cite{Voigt2016,Petit2010}. 
Because nearby sites experience similar tidal potential variations, a differential clock measurement cancels their common component.
The remaining modulation depends on the length of the baseline and on the site-dependent amplitudes and phases. 

\begin{figure}[!htbp]
\centering
\includegraphics[width=\textwidth,height=0.62\textheight,keepaspectratio]{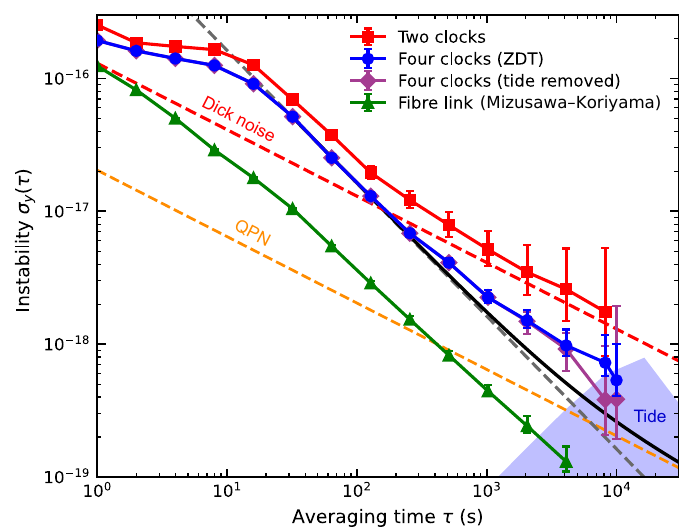}
\caption{\textbf{Fractional frequency instability of the clock comparisons.}
The upper boundary of the blue shaded region shows the Allan deviation of the predicted tide.
For the comparison between M1 and W1 (red squares), gaps in atomic interrogation introduce Dick noise, with a calculated limit of $1.3 \times 10^{-16}(\tau/\mathrm{s})^{-1/2}$ (red dashed), leaving the comparison above this region.
Interleaving the two clocks at each site (blue circles) suppresses Dick noise and yields approximately $\tau^{-1}$ scaling at intermediate averaging times up to $\tau \sim 300$ s.
At an averaging time of 10,000 s (about three hours), the remote comparison reaches an Allan deviation of approximately $5 \times 10^{-19}$, within the blue shaded region.
The black curve shows the quadrature sum of the calculated quantum projection noise (QPN), $2.0 \times 10^{-17}(\tau/\mathrm{s})^{-1/2}$ (orange dashed), and the $1.6 \times 10^{-15}(\tau/\mathrm{s})^{-1}$ component fitted over 30--100 s (grey dashed).
After subtraction of a tidal template fitted to the same clock record, the long-term instability (purple diamonds) approaches this noise model.
Green triangles show the fibre-link instability evaluated out of loop using two independent fibres between Mizusawa and Koriyama.
The measured instability is well below the clock-comparison instability at longer averaging times.
}
\label{fig:2}
\end{figure}

For the Wako-Mizusawa baseline, the predicted fractional frequency variation due to the tide has a peak amplitude of approximately $2 \times 10^{-18}$.
Figure~\ref{fig:1}b shows the predicted tidal variation over 20 days, including the measurement interval.
The approximately 15-day amplitude modulation arises mainly from
interference between the M$_2$ and S$_2$ constituents.
The red box marks the measurements on 14--16 August 2026 (UTC).
The upper boundary of the blue shaded region in Fig.~\ref{fig:2} shows the Allan deviation of the tidal prediction in Fig.~\ref{fig:1}b, calculated over the three-day measurement interval.
The Allan deviation of the remote clock comparison falls below this boundary at an averaging time of about three hours, shorter than the approximately 12-hour semidiurnal period.

The frequency difference between remote clocks was measured at TCO2 (Koriyama) using a dead-time-free frequency counter with a $\Lambda$-type gate. The link instability (green triangles in Fig.~\ref{fig:2}), evaluated from an out-of-loop beat using two independent fibres between Mizusawa and Koriyama (Methods), remains below that of the clock comparisons and does not limit their stability. At short averaging times, the comparison instability reflects the quadrature sum of the clock-laser instabilities at the two sites. For the comparison using only two clocks, M1 and W1, the Allan deviation (red squares in Fig.~\ref{fig:2}) follows a $\tau^{-1/2}$ dependence at longer averaging times. Periodic gaps for preparation and readout can make rapid laser frequency fluctuations appear as slow variations in the clock comparison\cite{Schioppo2017}. We assume independent flicker frequency noise in the two lasers, with a 1-s Allan deviation of $1.5 \times 10^{-16}$ at each site. For our 1234-ms cycle with a 600-ms Ramsey dark time and two 17-ms $\pi/2$ pulses, the resulting Dick limit is $1.3 \times 10^{-16}(\tau/\mathrm{s})^{-1/2}$ (red dashed line in Fig.~\ref{fig:2}). The two-clock instability thus remains above the blue tidal region.

With interleaving, one ensemble at each site probes the shared
laser while the other is prepared and read out (Fig.~\ref{fig:1}a). Filling
these gaps suppresses the aliasing of laser-frequency noise, reducing Dick
noise and improving the stability of the remote
comparison\cite{Schioppo2017,Liu2025}. The comparison using all four clocks
(blue circles) initially follows an approximately $\tau^{-1}$ dependence
(grey dashed). The black curve is the quadrature sum of the calculated quantum
projection noise and a $\tau^{-1}$ component fitted over 30--100 s. With
10,000 s of averaging, the comparison reaches an Allan deviation of
approximately $5 \times 10^{-19}$, within the blue shaded tidal region. At the
longest averaging times, subtracting a tidal template fitted to the same clock
record brings the instability (purple diamonds) close to the black curve,
whereas the uncorrected comparison remains higher. This behaviour is consistent with a tidal contribution. Because the template was estimated from the same record, however, this comparison is a consistency check rather than an independent detection of the tide.

\FloatBarrier
\subsection{The differential tidal signal in the time domain}
\begin{figure}[!htbp]
\centering
\includegraphics[
  width=\textwidth,
  height=0.62\textheight,
  keepaspectratio
]{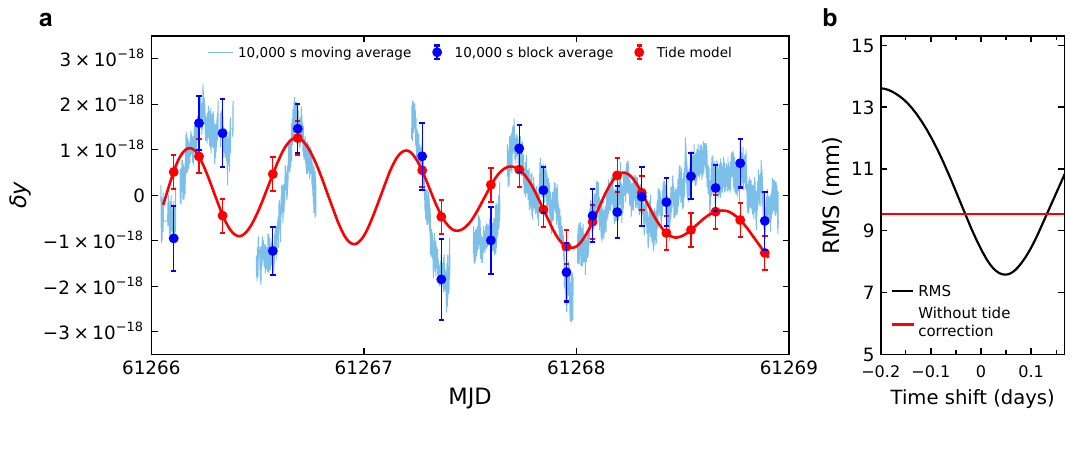}
\caption{\textbf{Time-resolved clock comparison and tidal-model residuals.}
\textbf{a}, 
A centred 10,000-s moving average (light blue) and 19 block averages (blue circles) of the clock record. 
The red line is the centred 10,000-s moving average of GT'. 
The red circles average the prediction at the retained sample times in each block. 
Both use unit amplitude and zero delay.
Blue error bars show clock standard uncertainties. Red bars show $\pm 3.4~\mathrm{mm}$ in equivalent height. 
\textbf{b}, 
Unweighted residual RMS for the same 16 blocks at every delay with $A=1$ fixed (black). 
The RMS is $8.4~\mathrm{mm}$ at zero delay and $7.6~\mathrm{mm}$ at a delay of $70~\mathrm{min}$. 
The uncorrected RMS is $9.5~\mathrm{mm}$ (red).
}
\label{fig:3}
\end{figure}

Figure~\ref{fig:3}a presents the time series of the measured fractional frequency difference together with the predicted differential tide during the interval marked in Fig.~\ref{fig:1}b. 
A 10,000-s moving average shows the temporal structure (light blue); 10,000-s block averages provide discrete comparison points (blue circles). 
Both are derived from 185,542 retained frequency samples. 
The red curve shows a centred 10,000-s moving average of the revised gravity-constrained
tidal prediction (GT'; Methods). Red circles average it at the retained sample times in each block.
Both include the fitted constant offset at unit amplitude and zero delay. The model error bars show
±3.4 mm in equivalent height.
The ocean-tide models predict different amplitudes and timings for the geopotential
variations (Extended Data Fig. 3d). Differences are smaller in the predicted gravity variations
(Extended Data Fig. 3c), showing that the clock record is sensitive to differences among ocean-tide
models.

We fitted the 16 common block averages with $A[\delta y_{\mathrm{pred}}(t-t_0)]_i+b$. 
The brackets denote an average over the retained clock sample times in block $i$. 
We fitted a non-negative amplitude scale $A$, a time lag $t_0$ (positive for a delay) and a free constant $b$. 
The fit gives $A = 0.96(27)$ and $t_0 = 70(54)$ min. 
Parentheses give standard uncertainties and the amplitude is consistent with unity.
For the delay scan (Fig.~3b), we fixed $A = 1$ and varied the delay from $-288$ to $+240$ min. 
Across the same 16 blocks, the equivalent-height RMS was $9.5~\mathrm{mm}$ for the uncorrected clock record and $8.4~\mathrm{mm}$ after subtracting the prediction at zero delay.
The RMS reached $7.6~\mathrm{mm}$ at a delay of $70~\mathrm{min}$. 
The horizontal reference in Fig.~3b uses the demeaned clock data before any model subtraction. 
The results depend on the tidal model (Methods, Extended Data Fig.~3d and Extended Data Table~1).

The measured modulation reflects changes in the potential difference between two moving terrestrial sites, arising from both variations in the gravity field and vertical displacement. 
For the degree-2 solid-Earth tide, the response is described by two
Love numbers: $h_2$, which characterizes radial displacement, and
$k_2$, which characterizes the gravitational potential induced by
the Earth's deformation.
The resulting surface-potential variation is proportional to
$1+k_2-h_2$, whereas the vertical displacement measured by GNSS is
proportional to $h_2$. 
To compare these complementary observables, we examined whether 10,000-s averages from GNSS stations near the clock sites could resolve the predicted differential vertical motion over the same observation interval (Extended Data Fig. 4).

\FloatBarrier
\section{Outlook}
The tidal comparison links the achieved clock stability to a geophysical signal on a subdaily timescale. Beyond this test, clock and GNSS observations could jointly probe Earth's interior through their different responses to tidal forcing. GNSS-based tidal tomography has used long-term semidiurnal surface deformation to constrain deep-mantle density\cite{Lau2017}. In that study, global GNSS data were stacked over up to 16 years, illustrating the benefit of sustained observations. Complementary clock measurements require potential and displacement predictions from the same interior model, including ocean mass effects. A clock link spanning regions with different predicted responses would provide a direct test of the associated potential contrast. Longer records and several baselines are needed to resolve individual tidal constituents; the measured clock-comparison noise can then guide estimates of the required observation time. Because GNSS and clocks have different sensitivities to ocean tides, combining the two techniques could help separate ocean tide effects from the Earth's internal response, provided that a common forward model and suitable observation sites are available.

Once long-term observations with clocks become feasible, empirical tidal models can be developed. Subtracting the estimated tidal signals from the observed time series will then open the way to detecting subdaily crustal deformation. 
High-rate GNSS has recovered subdaily slow-slip evolution, but correlated noise and limited vertical sensitivity complicate such analyses\cite{Itoh2022a}. Models of slow-slip events predict that the clock signal is dominated by height changes, with a smaller contribution from mass redistribution\cite{Tanaka2021}. Clock observations could therefore complement GNSS vertical displacements (Extended Data Fig. 5). This application requires evaluating the combined observations with a fault-slip model, including correlated noise and the contribution of the reference site. The gain should be assessed against the GNSS-only solution using the same observation interval.

Volcanic inflation provides another test, because gravity responds to both uplift and subsurface mass changes. During inflation at Sakurajima on 15 August 2015, gravity decreased by 6 $\mu$Gal \((6\times 10^{-8}\ \mathrm{m}\,\mathrm{s}^{-2})\) over six hours, while uplift inferred from tilt was approximately 3 cm\cite{Okubo2017}. The full inflation episode lasted approximately 12 hours, highlighting the need for observations on subdaily timescales. The expected gravity decrease per centimetre of uplift differs between magma and gas intrusion, at approximately $-2$ and $-3$ $\mu$Gal/cm, respectively. Distinguishing these scenarios requires separating the height and mass contributions to gravity. Their 3-$\mu$Gal difference over six hours corresponds to approximately 1 cm of independent height information for a free-air correction. Resolving this height change is challenging for GNSS (Extended Data Fig. 4). Models of such inflation predict that the clock potential change is dominated by uplift\cite{Tanaka2021}. Combining clocks with horizontal GNSS displacements and gravity could help identify the intruding material, provided the source model includes both deformation and mass redistribution.

On longer timescales, the Wako-Mizusawa baseline could monitor postseismic deformation following the 2011 Tohoku-Oki earthquake. GNSS daily coordinates show Mizusawa rising relative to Wako at $16.8(2)\,\mathrm{mm\,yr^{-1}}$ during 2022-2026. Repeated clock measurements could test the corresponding potential change and, together with GNSS and gravimetry, constrain models of mantle viscoelastic relaxation\cite{Tanaka2021}. In one model, height changes dominate the potential variation, with mass contributions around 3\%. Assuming the current rate persists, two measurements about two years apart could detect the uplift at the $2\sigma$ level if each has an independent 1-cm standard uncertainty and other geophysical signals are negligible. Subtracting the observed height contribution from gravity changes could then help identify subsurface compression and expansion. This application requires repeatable potential measurements over years, in addition to the short-term stability demonstrated here.

Improved short-term stability would enable clocks to resolve smaller or faster potential variations. Longitudinal Ramsey interrogation of atoms transported in an optical lattice offers a prospective route towards continuous sensing\cite{Katori2021}.
Combining clock observations with GNSS and gravimetry could help distinguish deformation from mass redistribution.

\FloatBarrier

\begin{methods}

\subsection{Paired optical lattice clocks with interleaved operation}

Four optical lattice clocks were operated on the
$^1S_0-{}^3P_0$ clock transition of $^{87}\mathrm{Sr}$.
We refer to the clocks at Wako as W1 and W2, and to the
transportable clocks relocated to Mizusawa as M1 and M2.
W1 and M1 are the two identical transportable clocks described
in our previous work\cite{Takamoto2020,Ohmae2021}.
Newly developed W2 and M2 retain the basic design of W1 and M1
in a more compact form.

In each clock, atoms were confined in an intensity-stabilised
optical lattice at an operational magic wavelength\cite{Ushijima2018}.
The lattice depths were approximately $20\,E_{\mathrm r}$
for W1, M1 and M2, and $80\,E_{\mathrm r}$ for W2,
where $E_{\mathrm r}$ is the lattice photon recoil energy.
Clock interrogation was performed inside a blackbody radiation
(BBR) shield temperature-stabilised at $245\,\mathrm{K}$
with fluctuations within $10\,\mathrm{mK}$.
The bias magnetic field produced a Zeeman splitting of
approximately $280\,\mathrm{Hz}$ between the two $\pi$ clock
transitions with $m_F=\pm9/2$.
This splitting remained stable to within $\pm0.2\,\mathrm{Hz}$.
As no collisional shift was resolved within a statistical uncertainty of order $10^{-18}$ in fractional frequency, no frequency correction was applied for fluctuations
in the trapped atom number.
The local clock comparisons W1–W2 at Wako and M1–M2 at Mizusawa each reached a fractional frequency instability of $4 \times 10^{-19}$ at an averaging time of approximately 20 hours.

At each site, the two clocks shared a clock laser stabilised
to a 42-cm reference cavity.
The estimated fractional frequency instability of each laser
was $(1\text{--}2)\times10^{-16}$ at an averaging time of 1 s.
The interleaved Ramsey sequences\cite{Schioppo2017,Liu2025}
had a cycle time $T_{\mathrm c}=1234\,\mathrm{ms}$,
a Ramsey dark time $T_{\mathrm R}=600\,\mathrm{ms}$
and two $\pi/2$ pulses of duration $t_{\mathrm p}=17\,\mathrm{ms}$ each.
Each ensemble's excitation fraction drove an independent servo
on its interrogation-path acousto-optic modulator (AOM).
After each measurement, that servo's accumulated frequency
correction was applied to the transmission-path AOM.
The two corrections were thus alternately fed forward
to the transmitted light.

The estimated atom numbers were 2600 for W1, 600 for W2,
900 for M1 and 4800 for M2.
The excitation contrast was $C=0.91(5)$ for W2
and $C=0.98(2)$ for each of the other clocks.
Combining the four independent quantum projection noise (QPN)
contributions, with equal weights for the two clocks at each site,
gives the differential QPN of the remote comparison:
\begin{equation}
\sigma_{\mathrm{QPN}}(\tau)
=
\frac{{T_{\mathrm c}^{1/2}}}{4\pi\nu_0 T_{\mathrm{eff}}}
\left(\sum_i \frac{1}{C_i^2N_i}\right)^{1/2}
\tau^{-1/2}
\simeq
2.0\times10^{-17}
(\tau/\mathrm{s})^{-1/2}.
\end{equation}
Here, $N_i$ and $C_i$ are the atom number and excitation contrast
of clock $i$, respectively, and
$\nu_0\simeq429.228\,\mathrm{THz}$.
The finite-pulse correction gives
$T_{\mathrm{eff}}=T_{\mathrm R}+4t_{\mathrm p}/\pi
\simeq0.62165\,\mathrm{s}$.

\subsection{Optical frequency transfer via a long-distance fibre link}

Wako and Mizusawa were connected by 574 km of installed telecommunications fibre, which was divided into four spans and joined by three repeater stations operating in telecommunication offices, TCO1, TCO2, and TCO3. The fibre lengths for the four spans, Wako–TCO1, TCO1–TCO2, TCO2–TCO3, and TCO3–Mizusawa, were 141 km, 136 km, 148 km, and 149 km, and the transmission losses at 1543 nm were 47 dB, 39 dB, 45 dB, and 52 dB, respectively. At each TCO, a repeater laser took the place of a passive mirror. Phase-locked to the weak incoming light, it launched a stronger signal back through the same span. At the sending end, a Michelson-type interferometer compared the returned light with a local reference. Feedback to a local frequency shifter suppressed phase noise from temperature and pressure changes, acoustic disturbances and mechanical motion\cite{Ma1994}. The shorter spans reduced the round-trip delay, allowing a feedback bandwidth of 300 Hz. Arm-balanced Mach-Zehnder interferometers on planar lightwave circuits provided compact, alignment-free readout with low phase noise\cite{Akatsuka2020}.

At Wako and Mizusawa, optical frequency combs linked
the atom-referenced 1397-nm clock lasers to the 1543-nm
transfer lasers.
The 1543-nm signals from the two clock sites travelled
by fibre to TCO2 (Koriyama), where their heterodyne beat
was used to compare the clock frequencies.
The link instability was evaluated out of loop using two independent fibres installed in parallel between Mizusawa and TCO2 (Koriyama). The transfer signals travelled along the two fibres, and their beat was measured. With a 1-s $\Lambda$-type gate, the measured link instability was below $2 \times 10^{-19}$ at an averaging time of 4,000 s, well below the clock-comparison instability (Fig.~\ref{fig:2}). Details regarding the characterization of the laser repeater and the fibre link are intended for separate publications. 

\subsection{Tidal potential at the clock sites}

The differential tidal potential variations \cite{Voigt2016,Petit2010} between the two atomic interrogation sites in Fig. 3 were modelled as follows. As shown below, differences among ocean tide models can produce larger discrepancies in clock observations than in gravity observations. We therefore developed a method to examine the ocean tide contribution in combination with model predictions and gravity measurements, and compared the estimates with those obtained from existing ocean tide models.

In the model computation, latitude, longitude, and elevation at Wako and Mizusawa were set to (\(35.7766^{\circ}\,\mathrm{N},\ 139.6118^{\circ}\,\mathrm{E},\ 35\,\mathrm{m}\)) and (\(39.1360^{\circ}\,\mathrm{N},\ 141.1330^{\circ}\,\mathrm{E},\ 63\,\mathrm{m}\)), respectively. The gravitational acceleration values used to convert potential variations into height variations were 9.7979 and 9.8015 $\mathrm{m\,s^{-2}}$ at Wako and Mizusawa, respectively. The solid Earth tide was calculated using TIDE4N with the 1,200 tidal constituents\cite{Tamura1987}, adopting the default Love numbers (\(h_2\) = 0.606, \(k_2\) = 0.299, \(h_3\) = 0.291, and \(k_3\) = 0.093) for all constituents, where the direct lunisolar tide-generating potential, the potential induced by deformation of the Earth and the change in background potential as the clock site moves are considered. Ocean tidal loadings were calculated using GOTIC2\cite{Matsumoto2001} and the NAO99 model with the Green’s function being replaced by gr.gbocen.wef.p01.ce of SPOTL v3.3.0.2 \cite{Agnew2012}, which includes the potential response. The potential change due to the direct gravitational attraction of ocean water mass was calculated by modifying the GOTIC2 subroutines. Adding the effects of loading and attraction, potential variations associated with the 21 tidal constituents were calculated with GOTIC2. In all these calculations, the potential sign convention was made consistent with the physical definition rather than the geodetic convention. The effects of Earth rotation were neglected. The results are shown in Extended Data Fig. 1a, b. For comparison, we calculated the response to the FES2022b ocean tide model using SPOTL, adopting the regional model for the seas around Japan and the global model elsewhere.

Nearly continuous gravity observations have been carried out at Wako with a gPhoneX gravimeter and at Mizusawa with a superconducting gravimeter (SG) TT70\cite{Tamura2023}. The scale factor of the gPhoneX was calibrated through simultaneous observations with the SG at Mizusawa in April–May 2022, with a relative calibration uncertainty of 0.08\%, before the instrument was installed at Wako. Tidal components were extracted from the observed gravity variations over the one-month period in August 2026 using BAYTAP-G software\cite{Tamura1991} where the atmospheric pressure response and drift were separated in a common manner. The standard deviations (SDs) were 0.06 \(\mu\)Gal at Mizusawa and 0.34 \(\mu\)Gal at RIKEN. The extracted tidal components of the observed gravity changes are shown in Extended Data Fig.~2a-f with solid-Earth and ocean tidal corrections, where the solid Earth tide correction was calculated using the delta factors of Dehant (1987)\cite{Dehant1987}. The RMS for the residual (Extended Data Fig.~2e) was 0.3 \(\mu\)Gal at Wako and 0.5 \(\mu\)Gal at Mizusawa. Longer-term comparisons at SG sites in Japan have reported discrepancies 
between model predictions and observations of less than 0.2\% \cite{Tamura2018}. Extended Data Fig.~2f shows the difference between the residuals at the two sites. Because the phases at Wako (W) and Mizusawa (M) differ in Extended Data Fig.~2e, the discrepancy between the model and observations does not cancel. The RMS residual was 0.5 \(\mu\)Gal. When using FES2022b, RMS was 0.8 \(\mu\)Gal at Wako and 1.1 \(\mu\)Gal at Mizusawa. The RMS residual for the difference between the two sites was 0.7 \(\mu\)Gal, and the phase differs from that of GOTIC2 (Extended Data Fig.~2f).

Extended Data Fig.~\ref{fig:ed1}c,d show the potential difference between Mizusawa and RIKEN predicted by TIDE4N and GOTIC2. The solid Earth and ocean tides are found to be nearly opposite in phase, resulting in partial cancellation. Consequently, the model predictions agree very well with the clock-measured potential variations in phase, and explain about half of the observed amplitude. Extended Data Fig. 3c and d compare the differential gravity and potential variations predicted using GOTIC2 and FES2022b. The figures show that the ocean tide contribution relative to the total signal is larger for potential variations than for gravity variations. Consequently, differences between the predictions obtained using the two ocean tide models are more pronounced for potential variations. 
This indicates that clocks have a different sensitivity to ocean tides than gravity measurements. To investigate this effect, we estimated the equivalent height change corresponding to the potential variation between the two sites, \(\delta H (\simeq (c^{2}/g) \delta y)\), using the following approach (we used GOTIC2 for the calculation, but the resulting \(\delta H\) agrees with that obtained using FES2022b to within approximately 4\%). 

The observed differential gravity change between the two sites (Extended Data Fig. 3b) can be written as 
\[ \delta g_{\mathrm{obs}}=\delta g_{\mathrm{s}}+\delta g_{\mathrm{o}}, \] 
where \(\delta g_{\mathrm{s}}\) and \(\delta g_{\mathrm{o}}\) represent the differential solid Earth and ocean tides, respectively. 
According to conventional solid Earth tide theory, the potential variation induced by the solid Earth tide, \(\delta H_{\mathrm{s}}\), is proportional to \(\delta g_{\mathrm{s}}\). Furthermore, if the potential variation induced by the ocean tide is also proportional to its gravity contribution, the observed potential variation can be simply expressed as
\[ \delta H_{\mathrm{pred}} =\delta H_{\mathrm{s}}+\delta H_{\mathrm{o}} =\alpha \delta g_{\mathrm{s}}+\beta \delta g_{\mathrm{o}}, \]
where
\[ \alpha= \frac{(1+k_2-h_2)}{(1+h_2-\frac{3}{2}k_2)} \frac{a}{2g_a}=1.94\ \mathrm{mm}/{\mu}\mathrm{Gal}. \]
Here, \(a\) is the Earth's radius and \(g_a\) is the mean surface gravity, and the degree-2 approximation is used. Extended Data Fig. 3a shows that the ocean tide-induced differential gravity and potential variations estimated using GOTIC2 are approximately linearly proportional to each other over MJD 61266--61269. 
From this relationship, we estimated \(\beta=-6.31(3) \,\mathrm{mm\,\mu Gal^{-1}}\). The intercept was \(-0.08(4)\) mm, and the correlation coefficient was -0.999. When taking the first, middle, and last 36-hour intervals of the three-day period, the estimated \(\beta\) values were \(-6.34(4)\), \(-6.28(5)\), and \(-6.30(5)\), respectively, while the corresponding intercepts were \(-0.09(5)\), \(-0.06(5)\), and \(-0.05(5)\). The value of \(\beta\) obtained using FES2022b with the 34 constituents decreased by approximately 4\% from that obtained using GOTIC2, with the intercept of \(0.02(3)\) mm and a correlation coefficient of -0.999. The calculation was based on hourly data. 
This result indicates that a 1 \(\mu\)Gal difference between ocean tide models can produce a potential difference of approximately 6 mm in equivalent height. Next, in the above equation for gravity, we estimate the ocean tide contribution as \(\delta g_{\mathrm{o}}=\delta g_{\mathrm{obs}}-\delta g_{\mathrm{s}}\) without directly using the ocean tide model. Substituting this expression into the equation for the potential gives
\[ \delta H_{\mathrm{pred}} =(\alpha-\beta)\delta g_{\mathrm{s}}+\beta \delta g_{\mathrm{obs}}. \]
Because \(\delta g_{\mathrm{obs}}\) processed with BAYTAP does not include long-period tidal components, the long-period component was calculated using GOTIC2.
The above treatment means that we use the model-derived relation between differential ocean-tide gravity and potential variations to convert the observed gravity residual into an estimated ocean-tide potential contribution. The uncertainty estimate accounts for a 1\% uncertainty in the potential variation by the solid Earth tides, the fitting uncertainty in \(\beta\), the combined uncertainty in \(\delta g_{\mathrm{obs}}\) at the two sites (0.51 \(\mu\)Gal), estimated from the scale factors and maximum amplitudes of individual tidal constituents, and the uncertainty in the instrumental scale factor at Wako. The error bars were calculated as the root-sum-square of these contributions. Among these contributions, \(\delta g_{\mathrm{obs}}\) had the largest contribution of 3.2 mm, while the sum of the other contributions was 1.1 mm.

The atmospheric pressure difference at Mizusawa relative to Wako decreased almost linearly by 2.3 hPa over MJD 61266--61269, with a standard deviation of 0.4 hPa for variations at subdiurnal timescales. The vertical displacement difference due to atmospheric pressure loading was calculated using MERRA-2 atmospheric reanalysis data provided through the International Mass Loading Service \cite{Petrov2004}. The resulting vertical displacement rate between the two sites was \(0.090(9)\) mm/day. The corresponding gravitational attraction effect was also less than 1 mm. Therefore, we did not include atmospheric pressure effects in the model of potential variations over the three-day period.

The magnitude of non-tidal ocean loading effects between the two sites was roughly estimated using data provided by the Atmospheric Attraction Computation Service (Atmacs), operated by the German Federal Agency for Cartography and Geodesy (BKG). The non-tidal ocean loading effects are based on ocean-bottom pressure anomalies simulated by the Max Planck Institute Ocean Model (MPIOM) \cite{antokol2024}. The vertical displacements at Mizusawa (northeastern Japan), Kamioka (central Japan), and Ishigaki (southern Japan) showed nearly common trends, with approximately 2 mm of subsidence over the three-day period. The standard deviations of the differential vertical displacements were 0.23 mm for Mizusawa--Ishigaki and 0.06 mm for Mizusawa--Kamioka, with no discernible trends over the three-day period. The gravitational attraction and deformation contributions were found to be nearly equal in the case of ocean tide loading. Assuming that the same relationship holds for non-tidal ocean loading, the combined effects of vertical deformation and gravitational attraction are expected to be less than 1 mm. We therefore neglected these effects in the present comparison.

The red curve marked by GT’ in Extended Data Fig. 3d shows the estimated equivalent height variation \(\delta H_{\mathrm{pred}}\). For comparison, we also show the results obtained using GOTIC2 and FES2022b ocean tide models. We find that the predicted variations differ among the models in amplitude by several millimetres to as much as 1 cm, and in phase by approximately 1–2 hours. The RMS residuals obtained using GOTIC2 and FES2022b differed from that obtained using GT' by +0.5 mm and +2.2 mm, respectively (Extended Data Table 1). In GT', which uses \(\delta g_{\mathrm{obs}}\), \(\delta H_{\mathrm{pred}}\) begins to decrease after MJD 61268.5, whereas no such trend is observed with GOTIC2 or FES2022b. When the model fitting is applied to the clock observations, with the scale factor fixed and the phase shift treated as a free parameter, the RMS residual increased by 0.5 mm for GOTIC2 compared with GT', while the time shift increased by 16 min. For FES2022b, the RMS residual increased by 0.6 mm, and the time shift increased by 65 min, compared with GT'. 
Among the three models compared in Extended Data Table 1, the two based on GOTIC2, which showed better agreement with the gravity observations, yielded smaller phase shifts than FES2022b. Furthermore, when both the phase and scale factor were treated as free parameters in the fitting, the amplitude includes unity within the 2\(\sigma\) uncertainty range for all models. The phase shifts for GT and FES2022b fall outside the 2\(\sigma\) range, although GT is only marginally outside it, whereas FES2022b shows a larger deviation. The GOTIC2 tailored to the Japanese region, which shows better agreement with gravity observations, provides better phase agreement with the clock measurements than FES2022b, whereas the amplitude obtained using FES2022b deviates less from unity.

The corresponding gravity variations calculated using the same models show much smaller relative differences in both amplitude and phase (Extended Data Fig. 3c). In model GT’, we assumed that the gravity observations could be fully explained by the modelled tidal contributions. Therefore, considering the different distance dependencies of potential and gravity, if confirmed by longer observations, the approximately 70-min delay obtained by fitting the clock measurements (Fig.~\ref{fig:3}b) could indicate either that GOTIC2 does not fully capture the spatiotemporal variations in ocean mass at relatively large distances, or that our assumption of attributing the entire difference between the observed tidal gravity component and the solid Earth tide prediction to ocean tides is not fully valid. The latter possibility would imply that the observed gravity variations also contain signals correlated with tides, such as local groundwater variations.

\begin{extendeddatafigure}[!htbp]
\centering
\includegraphics[width=\textwidth,height=0.62\textheight,keepaspectratio]{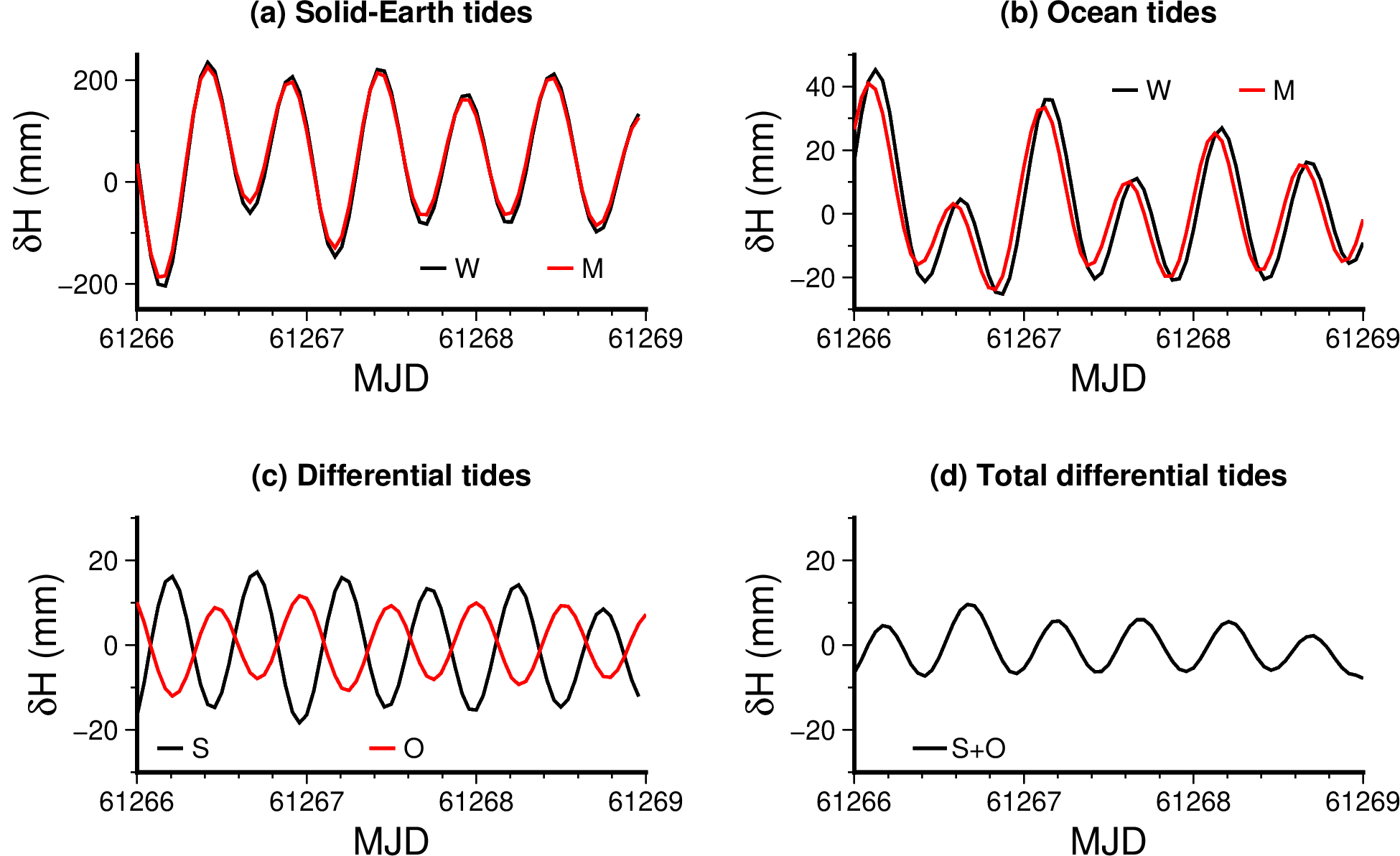}
\caption{\textbf{Theoretical tides.} (a) Calculated solid Earth tides at Wako (W) and Mizusawa (M). The horizontal axis shows MJD (the day of year (DOY) 226--229 in 2026), and the vertical axis shows potential variations expressed in terms of height (mm). (b) Calculated ocean tides at Wako (W) and Mizusawa (M) using GOTIC2. (c) Potential difference at Mizusawa relative to Wako. S denotes the solid Earth tide shown in (a). O denotes the ocean tide shown in (b). (d) The sum of S and O in (c).}
\label{fig:ed1}
\end{extendeddatafigure}

\FloatBarrier

\begin{extendeddatafigure}[!htbp]
\centering
\includegraphics[width=\textwidth,height=0.62\textheight,keepaspectratio]{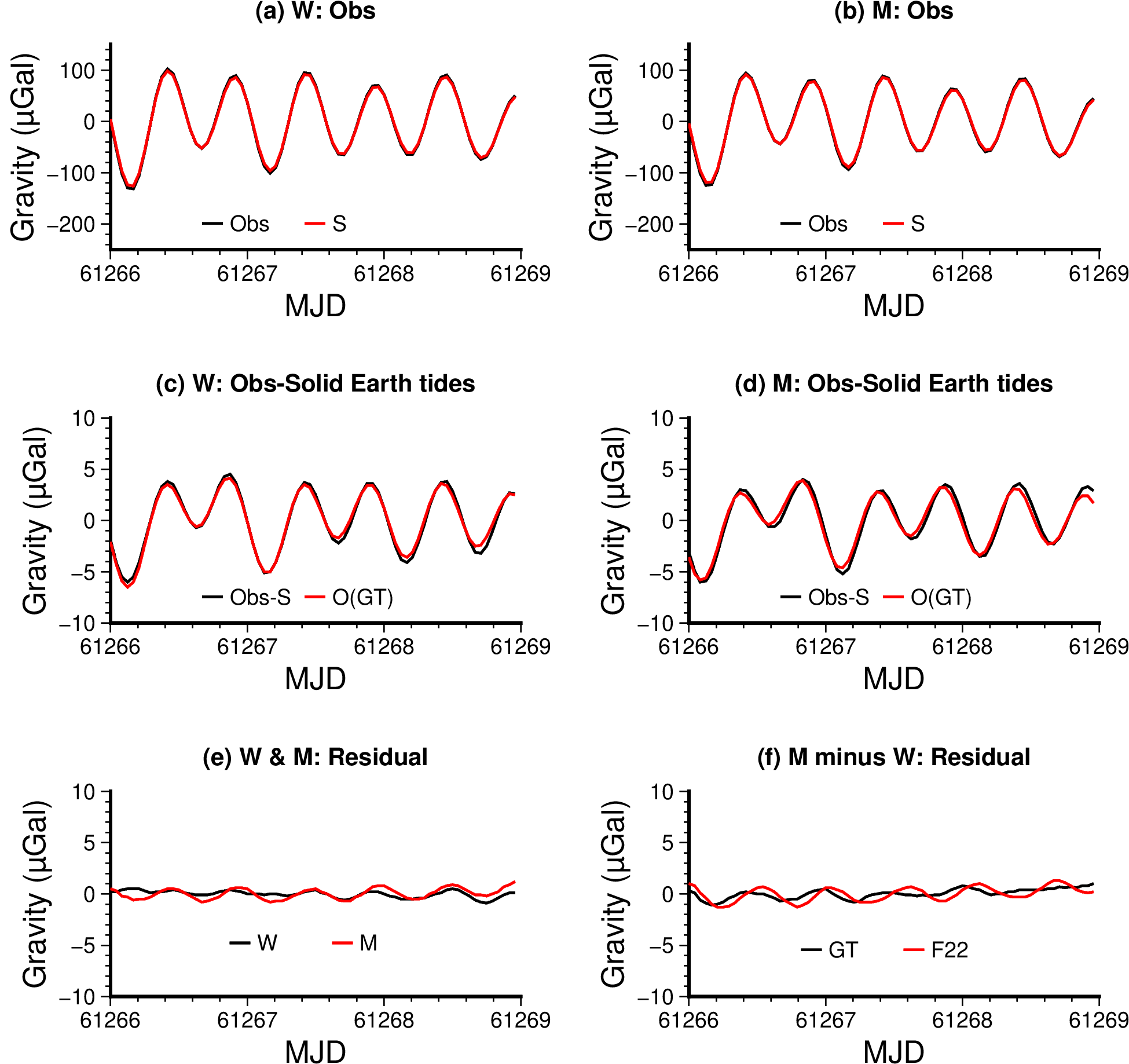}
\caption{\textbf{Gravity observations.} The horizontal axis shows MJD. (a, c) Observed gravity (Obs), solid Earth tides (S), and ocean tides calculated using GOTIC2 (GT) at Wako. The observations are hourly averages of the 1-second sampling data. (e) Residual gravity after subtracting the solid Earth and ocean tides from the observations. (b, d) Corresponding results for Mizusawa. (f) GT: The red line (M) minus the black line (W) in Extended Data Fig.~\ref{fig:ed2}e. F22: The case with GOTIC2 being replaced by FES2022b.}
\label{fig:ed2}
\end{extendeddatafigure}

\begin{extendeddatafigure}[!htbp]
\centering
\includegraphics[width=\textwidth,height=0.62\textheight,keepaspectratio]{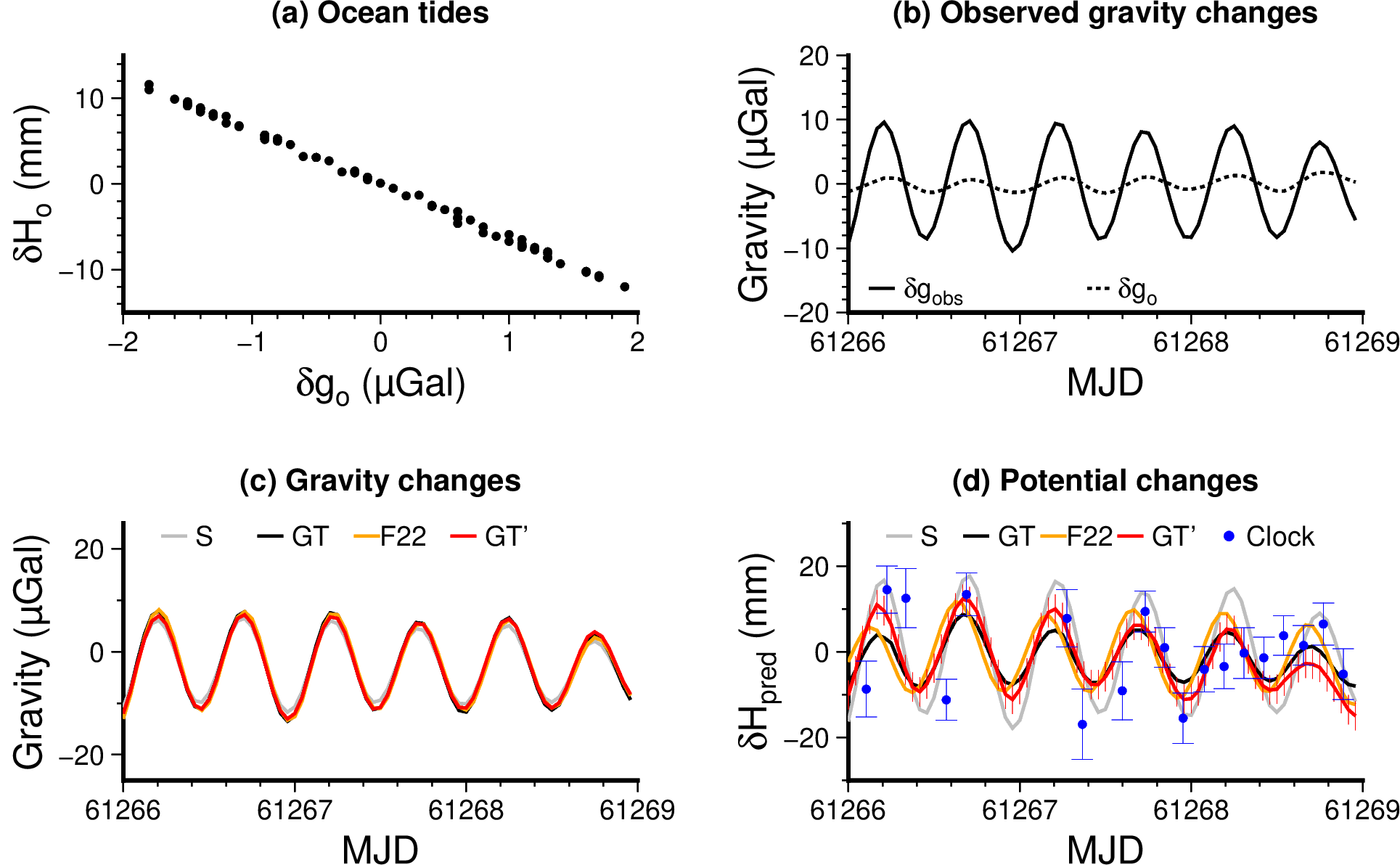}
\caption{\textbf{Tidal potential prediction.} (a) Ocean tide-induced gravity variations (horizontal axis) and potential variations (vertical axis) calculated using GOTIC2 over MJD 61266--61269 between Mizusawa and Wako.
(b) Observed gravity variations at Mizusawa relative to Wako. The black dashed line represents the ocean tide contribution estimated using the method described above. 
(c) Calculated gravity variations at Mizusawa relative to Wako. S denotes solid Earth tides, and GT, F22, and GT' denote the sum of S and ocean tides calculated using GOTIC2, FES2022b, and the method described, respectively.
(d) Same as (c), but showing potential variations. Clock measurements (blue) are superimposed.
}
\label{fig:ed3}
\end{extendeddatafigure}

\FloatBarrier
\begin{extendeddatatable}
\centering
\caption{Results of fitting for different combinations of phase and scale.}
\label{tab:fitting_results}
\begin{tabular}{ll l c c c c}
\hline
Phase & Scale & Model & Shift (min) & Scale & RMS (mm) \\
\hline
\multirow{4}{*}{Fixed} & \multirow{4}{*}{Fixed}
 & GT$'$ & 0 & 1 & 8.4 \\
 & & GT  & 0 & 1 & 8.9 \\
 & & F22 & 0 & 1 & 10.6 \\
 & & Null & 0 & -- & 9.5 \\
 \hline
\multirow{3}{*}{Free} & \multirow{3}{*}{Fixed}
 & GT$'$ & 70 & 1 & 7.6 \\
 & & GT  & 86 & 1 & 8.1 \\
 & & F22 & 135 & 1 & 8.2 \\
\hline
\multirow{3}{*}{Free} & \multirow{3}{*}{Free}
 & GT$'$ & 70(54) & 0.96(27) & 7.6 \\
 & & GT  & 85(40) & 1.46(41) & 7.8 \\
 & & F22 & 134(45) & 0.87(27) & 8.1 \\
\hline
\end{tabular}
\end{extendeddatatable}

\FloatBarrier

\noindent\textbf{Amplitude, delay and no-tide test}
We jointly fitted non-negative amplitude $A$, delay $t_0$ and offset $b$ by unweighted least squares. 
For GT', 30,000 Gaussian refits used independent 3.4-mm hourly errors and clock covariance estimated with a 10,000-s Bartlett kernel after subtracting unshifted GT'. 
The standard deviations of the refits gave the parameter uncertainties. 
Under $A = 0$, we fitted a constant alone. 
We calibrated the reduction in residual sum of squares by repeating the full delay search on
100,000 Gaussian no-tide realizations with the hourly prediction held fixed. 
For this test, we estimated covariance from the clock record before subtracting the tidal prediction. 
The no-tide test yielded $p = 0.036$, supporting the presence of a tidal signal in the clock record.

\FloatBarrier

\subsection{Detection of tidal displacements by GNSS}
We processed the GEONET GNSS data at sites 1171 (35.7580$^{\circ}$N, 139.6445$^{\circ}$E; $\sim 3.6$~km from W1 and W2), the closest GNSS site to W1 and W2 and 0029 (39.1106$^{\circ}$N, 141.2040$^{\circ}$E; $\sim 6.7$~km from M1 and M2), the closest GNSS site to M1 and M2. Both sites record GNSS signals every $30$ seconds.

We estimated the position of these GNSS sites at every epoch ($30$ seconds) and every $10,000$ seconds between 14 August 2026 at 00:00:00 UTC and 16 August 2026 at 23:59:30 UTC with the software MRTKLIB (\url{https://github.com/h-shiono/MRTKLIB})\cite{Takasu2009}, which performs Precise Point Positioning from the GNSS data. The MADOCA product\cite{Kawate2023} constrains GNSS satellite orbits.

While modelled tidal displacements are often removed when we are interested in non-tidal displacements, this study does not do so because we test whether kinematic positioning can extract tidal displacements. Extended Data Fig. 4 compares the vertical displacements of GNSS site 0029 relative to 1171 every $30$ seconds, those averaged over $10,000$ seconds, and the predicted ones\cite{Matsumoto2001,Agnew2012}. With these stations, processing settings and observation interval, the differential tidal displacement is not clearly recovered. This failure is partly because the GNSS positioning in the vertical component is noisier than the horizontal components. It is also due to the frequency dependence of GNSS measurements, which is usually proportional to $f^{-\alpha}$, where $f$ denotes frequency and $\alpha$ is usually between 1 and 2\cite{Genrich2006,Itoh2022b}. This frequency dependence results in significant drift in the time series, hindering the recovery of tidal displacements.

\begin{extendeddatafigure}[!htbp]
\centering
\includegraphics[width=\textwidth,height=0.62\textheight,keepaspectratio]{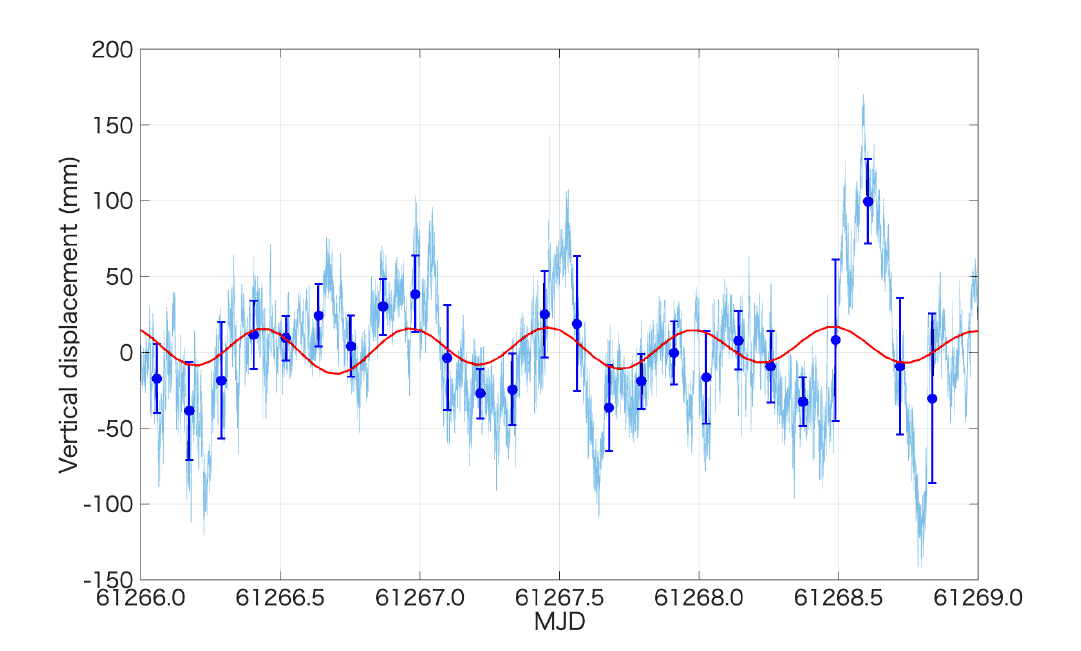}%
\caption{\textbf{Observed and calculated vertical displacements at GEONET GNSS site 0029 with respect to 1171.} The light blue curve shows the observed vertical displacements with a sampling rate of $30$ seconds. The filled blue circles are those averaged over $10,000$ seconds with standard deviations. The red curve shows the vertical displacement calculated using the method described in the “Methods” section (TIDE4N for solid-Earth and GOTIC2 for ocean tides).}
\label{fig:ed4}
\end{extendeddatafigure}

\FloatBarrier

\subsection{Detecting short-term slow slip events}
Along plate boundaries, slow slip events (SSEs), in which faults slip more slowly than during regular earthquakes, frequently occur near regions expected to host future megathrust earthquakes\cite{Obara2016}. The durations of documented SSEs span a wide range, from several days to several years or longer. Because the occurrence of an SSE may be associated with an increased likelihood of an earthquake, detecting SSEs as early as possible is important. Here, we simulated a hypothetical, spatially distributed slip event with a peak slip of 4 cm and a moment magnitude of \(\mathrm{M}_\mathrm{w}\) 6.4, occurring over six hours in the Nankai Trough region in southwestern Japan, where SSEs have been observed in the past. We compared the detectability of this event using GNSS stations alone, with an average spacing of 20 km, against that achievable by combining GNSS with optical lattice clocks (OLCs). The total surface displacements expected from this slip event were calculated using elastic dislocation theory\cite{Okada1985}. The maximum horizontal and vertical displacements were approximately 9 mm and 7 mm, respectively. These displacements were treated as the true values, and synthetic observations were generated by adding white noise. For GNSS, positioning errors over a six-hour averaging period were assumed to be 1 cm horizontally and 3 cm vertically. To demonstrate the potential performance of optical lattice clocks, we assumed a future high-precision clock with a vertical positioning-equivalent uncertainty of 5 mm. We assumed that the reference clock was located sufficiently far from the SSE region that it was unaffected by SSE-related vertical displacement. Fault slip was then estimated by inverting the synthetic observations using the method of Fukuda et al.\cite{Fukuda2008}.

Extended Data Fig. 5 compares the results obtained using GNSS alone, replacing the vertical displacement measurements at all existing GNSS stations with OLC-level measurements, and replacing them at only three stations. With GNSS alone, the estimated slip spreads around the true distribution, and spurious slip is also inferred in other regions. In contrast, replacing the vertical displacement measurements with OLC-level measurements allows the true slip distribution to be recovered more accurately in this simulation. Furthermore, Extended Data Fig.~5c,d show that substantial improvements can be achieved even when measurements at only three stations are replaced. These results suggest that integrating clocks into existing GNSS networks could enable earlier and clearer identification of SSEs.

Recent seismological studies have also predicted scaling relationships between slow-slip events and their energy release\cite{Ide2023}. Determining whether slow slip occurs across a broad range of timescales is a central challenge in understanding earthquake-generation mechanisms. By opening up an observational window into timescales and signals that have remained difficult to resolve with existing techniques such as GNSS, OLCs could help address this fundamental question in seismology.

\begin{extendeddatafigure}[!htbp]
\centering
\includegraphics[width=\textwidth,height=0.62\textheight,keepaspectratio]{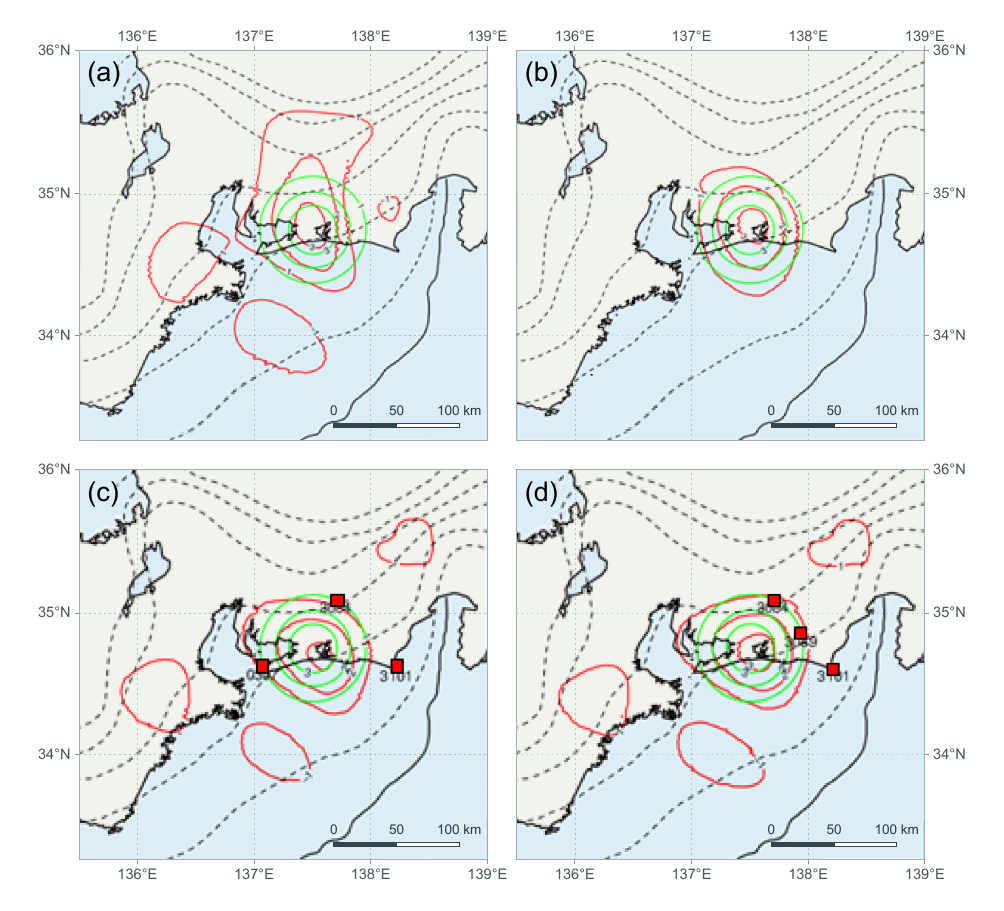}
\caption{\textbf{Distribution of fault slip associated with the SSE estimated from synthetic observations.} Green and red contours show the true and estimated slip distributions, respectively, on the plate interface, with a contour interval of 1 cm. The peak slip of the true distribution (green) is 4 cm, while the red contours show the slip estimated from the synthetic observations. The dashed lines indicate the depth contours of the upper surface of the Philippine Sea Plate at 10 km intervals. (a) GNSS only, with stations spaced approximately 20 km apart. (b) Vertical displacement observations at all GNSS stations are replaced by clock measurements. (c) Clock measurements replace GNSS vertical displacement observations at only the three locations indicated by the red squares. (d) Same as (c), but with a different set of three clock locations.}
\label{fig:ed5}
\end{extendeddatafigure}

\FloatBarrier

\end{methods}

\FloatBarrier
\renewcommand{\refname}{References}
\bibliographystyle{naturemag}
\bibliography{references}
\begingroup
\small
\setlength{\parskip}{4pt}
\section{Data availability}
The data that support the findings of this study are available from the corresponding author.

\subsection{Code availability}
TIDE4N and BAYTAP-G can be obtained from the original authors upon reasonable request. GOTIC2 and SPOTL are available from \url{https://www.miz.nao.ac.jp/rise/s/nao99/index_En.html} and \url{https://igppweb.ucsd.edu/~agnew/Spotl/spotlmain.html}, respectively. The FES2022 Tide product was funded by CNES, produced by LEGOS, NOVELTIS and CLS and made freely available by AVISO. CNES, 2024. FES2022 (Finite Element Solution) Ocean Tide (Version 2022) [Data set]. CNES. \url{https://doi.org/10.24400/527896/A01-2024.004}

\section{Acknowledgements}
We acknowledge NTT EAST, Inc. and NTT DOCOMO, Inc. for their support in establishing the optical fibre link used in this study.
We acknowledge SHIMADZU Corp. and AISIN Corp. for their contributions to the development of optical lattice clocks and their transportation to NAOJ.
We thank N. Ohmae and Q. d'Armagnac de Castanet for their contributions to clock laser development.
We used GNSS data provided by the Geospatial Information Authority of Japan. We thank H. Sakaue for providing the slow-slip simulation result. 

\section{Funding}
This study was supported by the Japan Science and Technology Agency (JST) MIRAI Programme (grant number JPMJMI18A1).
This study was partly supported by the Ministry of Education, Culture, Sports, Science and Technology (MEXT) of Japan, under The Third Earthquake and Volcano Hazards Observation and Research Program (Earthquake and Volcano Hazard Reduction Research).

\section{Author contributions}
I.U., M.T., and H.K. developed the experimental setup. 
I.U. and M.T. collected and analysed the experimental data. 
T.A., H.I., T.H., K.O., and T.S. developed the fibre link and the planar-lightwave-circuit (PLC) fibre-noise canceller.
Y.T. (Tanaka), Y.A., T.J., and Y.T. (Tamura) conducted geodetic observations and analyses. 
M.T. and H.K. wrote the clock part of the manuscript. 
Y.T. (Tanaka) and Y.A. wrote the geodetic part of the manuscript. 
H.K. conceived and supervised the project. 
All authors discussed the experimental results and reviewed the manuscript.

\section{Competing interests}
The authors declare no competing interests.

\section{Correspondence}
Correspondence and requests for materials should be addressed to H.K. at katori@amo.t.u-tokyo.ac.jp.

\endgroup

\end{document}